\documentclass[twocolumn]{aastex701}
\let\listofchanges\undefined 
\usepackage[markup=default]{changes} 
\definechangesauthor[name=Claude, color=orange]{AI} 
\def\sout{\bgroup \ULdepth=-.55ex \ULset} 
\usepackage{xstring} 

\DeclareRobustCommand{\valhot}[1]{%
  \IfEqCase{#1}{%
    {n-sel}{35}%
    {n-meas}{32}%
    {n-undecided}{0}%
    {n-sb2}{0}%
    {n-exp}{4.0}%
    {n-exp-half}{2.0}%
    {n-exp-two}{7.7}%
    {p-le}{0.01}%
    {p-ge}{1.00}%
    {p-two}{0.000}%
    {p-half}{1.000}%
    {g-min}{6.6}%
    {g-max}{11.1}%
    {pdark-min}{0.36}%
    {pdark-max}{0.93}%
    {pdark-med}{0.92}%
    {snr-med}{80}%
    {excl-min}{76}%
    {excl-max}{100}%
    {c-med}{0.86}%
    {exp-lo}{1}%
    {exp-hi}{8}%
    {exp-lo-1sig}{2}%
    {exp-hi-1sig}{6}%
    {p-ge-obs}{100}%
    {p-zero}{1}%
    {lam-best}{0.05}%
    {lam-lo}{0.05}%
    {lam-hi}{0.53}%
    {mu-best}{2.78}%
    {mu-lo}{1.06}%
    {mu-hi}{--}%
    {mu-excl-one}{100}%
    {mu-excl-zero}{100}%
    {n-exp-inj}{3.8}%
    {p-zero-inj}{1}%
    {g-max-parent-sky}{11.9}%
    {fwhm-broad}{54, 63, 64, and 67}%
    {n-parent-sky}{139}%
    {ks-parent}{0.88}%
    {n-pool}{158}%
    {p-med-pool}{1259}%
    {p-med-sel}{1213}%
    {n-on-list}{29}%
    {n-sb2-on-list}{0}%
  }[\PackageError{val}{Undefined key hot/#1}{}]%
}

\DeclareRobustCommand{\valcool}[1]{%
  \IfEqCase{#1}{%
    {n-sel}{24}%
    {n-meas}{24}%
    {n-undecided}{0}%
    {n-sb2}{16}%
    {n-exp}{11.7}%
    {n-exp-half}{5.9}%
    {n-exp-two}{18.2}%
    {p-le}{0.98}%
    {p-ge}{0.05}%
    {p-two}{0.195}%
    {p-half}{0.000}%
    {g-min}{10.8}%
    {g-max}{13.5}%
    {pdark-min}{0.20}%
    {pdark-max}{0.72}%
    {pdark-med}{0.37}%
    {snr-med}{37}%
    {excl-min}{63}%
    {excl-max}{99}%
    {c-med}{0.84}%
    {exp-lo}{7}%
    {exp-hi}{16}%
    {exp-lo-1sig}{9}%
    {exp-hi-1sig}{14}%
    {p-ge-obs}{5}%
    {p-zero}{0}%
    {lam-best}{2.15}%
    {lam-lo}{1.21}%
    {lam-hi}{18.72}%
    {mu-best}{0.30}%
    {mu-lo}{0.01}%
    {mu-hi}{0.79}%
    {mu-excl-one}{100}%
    {mu-excl-zero}{96}%
    {mu-drivers}{C3 and C23}%
    {n-parent-sky}{86}%
    {ks-parent}{0.82}%
    {n-parent-sky-g16}{431}%
    {ks-parent-g16}{0.29}%
    {n-pool}{69}%
    {p-med-pool}{782}%
    {p-med-sel}{437}%
    {n-on-list}{15}%
    {n-sb2-on-list}{11}%
    {pdark-max-strict}{0.72}%
  }[\PackageError{val}{Undefined key cool/#1}{}]%
}

\DeclareRobustCommand{\valall}[1]{%
  \IfEqCase{#1}{%
    {mu-best}{1.08}%
    {mu-lo}{0.94}%
    {mu-hi}{1.23}%
    {mu-tension-p}{0.000}%
    {exp-lo}{10}%
    {exp-hi}{22}%
    {n-dec}{56}%
    {excl-med}{86}%
    {n-meas}{56}%
    {n-sb2}{16}%
    {n-exp}{15.7}%
    {lam-best}{1.01}%
    {lam-lo}{0.65}%
    {lam-hi}{1.54}%
    {p-two}{0.000}%
    {p-half}{0.002}%
    {p-in}{1.00}%
    {n-remaining}{3}%
    {n-sel}{59}%
    {n-missed}{3.1}%
    {hours-spent}{4.8}%
    {n-meas-total}{72}%
    {n-sel-total}{77}%
  }[\PackageError{val}{Undefined key all/#1}{}]%
}

\DeclareRobustCommand{\valfast}[1]{%
  \IfEqCase{#1}{%
    {n-sel}{18}%
    {n-meas}{16}%
    {n-sb2}{0}%
    {n-undecided}{5}%
    {n-no-peak}{1}%
    {n-single}{11}%
    {n-broad}{8}%
    {exp-map}{1.0}%
    {exp-inj}{0.4}%
    {c-inj-lo}{0}%
    {c-inj-hi}{38}%
    {kraft-teff}{6200}%
    {kraft-bprp}{0.69}%
    {n-narrow}{3}%
    {fwhm-broad}{54, 63, 64, and 67}%
    {fwhm-lo}{11}%
    {fwhm-hi}{43}%
    {fwhm-cut}{15}%
  }[\PackageError{val}{Undefined key fast/#1}{}]%
}

\DeclareRobustCommand{\valhotall}[1]{%
  \IfEqCase{#1}{%
    {n-dec}{43}%
    {n-exp}{4.1}%
    {p-zero}{1}%
    {n-sel}{53}%
    {g-min}{5.9}%
    {g-max}{11.1}%
    {pdark-med}{0.92}%
  }[\PackageError{val}{Undefined key hotall/#1}{}]%
}

\DeclareRobustCommand{\valsbtwo}[1]{%
  \IfEqCase{#1}{%
    {dv-min}{6}%
    {dv-max}{35}%
    {q-min}{0.44}%
    {q-max}{0.96}%
    {n-in-range}{14}%
  }[\PackageError{val}{Undefined key sb2/#1}{}]%
}

\DeclareRobustCommand{\valallsky}[1]{%
  \IfEqCase{#1}{%
    {n-strict}{3{,}987}%
    {n-keck-bright}{1{,}177}%
    {n-cuts}{821}%
    {hours-keck-bright}{80}%
    {nights-keck-bright}{9}%
    {n-keck}{3{,}120}%
    {hours-keck}{3483}%
    {g-med}{14.5}%
    {n-on-candidate-list}{1{,}926}%
    {n-cuts-on-list}{778}%
    {n-hot}{233}%
    {hours-hot}{9}%
    {shutter-hot}{0.9}%
    {n-cool}{195}%
    {hours-cool}{20}%
    {shutter-cool}{13.9}%
    {n-k}{715}%
    {hours-k}{49}%
    {snr}{35}%
    {overhead}{120}%
    {n-orbits}{135{,}489}%
    {n-lt20}{5{,}103}%
    {n-gold}{632}%
    {n-strict-total}{117{,}583}%
    {m-gold-lo}{0.5}%
    {m-gold-hi}{0.9}%
  }[\PackageError{val}{Undefined key allsky/#1}{}]%
}

\DeclareRobustCommand{\valsbtwocal}[1]{%
  \IfEqCase{#1}{%
    {n-singles}{404}%
    {n-train}{200}%
    {n-test}{200}%
    {floor-fgk-lo}{0.02}%
    {floor-fgk-hi}{0.04}%
    {floor-m}{0.11}%
    {floor-g-lo}{0.022}%
    {floor-g-hi}{0.027}%
    {floor-m2}{0.108}%
    {floor-g8}{0.022}%
    {noise-factor}{6.1}%
    {tail}{99}%
    {n-false}{1}%
    {far}{0.5}%
    {far-ul}{2.3}%
  }[\PackageError{val}{Undefined key sb2cal/#1}{}]%
}

\DeclareRobustCommand{\valcomp}[1]{%
  \IfEqCase{#1}{%
    {snr}{30}%
    {n-wide}{440}%
    {wide-ll}{99.3}%
    {k-close}{288}%
    {n-close}{330}%
    {close}{87}%
    {ratio-m-med}{0.77}%
    {ratio-m-lo}{0.64}%
    {ratio-m-hi}{0.88}%
  }[\PackageError{val}{Undefined key comp/#1}{}]%
}

\DeclareRobustCommand{\valobs}[1]{%
  \IfEqCase{#1}{%
    {date-first}{2026 December 7}%
    {date-last}{2026 December 22}%
    {snr-min}{29}%
    {snr-max}{184}%
    {snr-cool-lo}{29}%
    {snr-cool-hi}{41}%
    {snr-hot-lo}{36}%
    {snr-hot-hi}{182}%
    {texp-min}{2}%
    {texp-max}{700}%
  }[\PackageError{val}{Undefined key obs/#1}{}]%
}

\DeclareRobustCommand{\val}[2]{%
  \IfEqCase{#1}{%
    {hot}{\valhot{#2}}%
    {cool}{\valcool{#2}}%
    {all}{\valall{#2}}%
    {fast}{\valfast{#2}}%
    {hotall}{\valhotall{#2}}%
    {sb2}{\valsbtwo{#2}}%
    {allsky}{\valallsky{#2}}%
    {sb2cal}{\valsbtwocal{#2}}%
    {comp}{\valcomp{#2}}%
    {obs}{\valobs{#2}}%
  }[\PackageError{val}{Undefined group #1}{}]%
}

\usepackage{xspace} 
\newcommand{\pdark}{\ensuremath{p_\mathrm{dark}}\xspace} 
\newcommand{\Cref}{\ensuremath{C_\mathrm{ref}}\xspace} 
\newcommand{\Cobs}{\ensuremath{C_\mathrm{obs}}\xspace}

\newcommand{\Mstar}{\ensuremath{M_{\star}}\xspace}

\newcommand{\vsini}{\ensuremath{v \sin i}\xspace}

\newcommand{\kms}{km~s$^{-1}$\xspace}

\newcommand{\Msun}{\ensuremath{M_{\odot}}\xspace} 
 
\newcommand{\Mjup}{\ensuremath{M_{\mathrm{J}}}\xspace} 
 
\newcommand{\K}{\ensuremath{\mathrm{K}}\xspace}

\begin{document}

\title{Gaia Exoplanet Orbits, Demographics, and Evolution Survey (GEODES) III: \\ Twin Binaries Are Rare Among Gaia's G Dwarf Planet Candidates and Common Among M Dwarfs}

\author[0000-0003-0967-2893]{Erik A. Petigura}
\affiliation{Department of Physics \& Astronomy, University of California, Los Angeles, CA 90095, USA} 
\email[show]{petigura@astro.ucla.edu} 

\author[0000-0003-2649-2288]{Brendan P. Bowler} 
\affiliation{Department of Physics, University of California, Santa Barbara, Santa Barbara, CA 93106, USA} 
\email{}

\author[0000-0002-3725-3058]{Lauren M. Weiss}
\affiliation{Department of Physics and Astronomy, University of Notre Dame, Notre Dame, IN 46556, USA}
\email{}

\author[0000-0002-0531-1073]{Howard Isaacson} 
\affiliation{Department of Astronomy, University of California Berkeley, Berkeley CA 94720, USA} 
\email{}

\author[0000-0003-2646-3727]{Lauren I. Biddle} 
\affiliation{Department of Astrophysical Sciences, Princeton University, Princeton, NJ 08540, USA} 
\email{}

\author[0009-0005-0100-7612]{Jack Foley} 
\affiliation{Department of Physics \& Astronomy, University of California, Los Angeles, CA 90095, USA} 
\email{}

\author[0000-0003-4557-414X]{Kyle Franson} 
\altaffiliation{NHFP Sagan Fellow} 
\affiliation{Department of Astronomy \& Astrophysics, University of California, Santa Cruz, CA 95064, USA} 
\affiliation{Department of Astronomy, University of Michigan, Ann Arbor, MI 48109, USA} 
\email{}

\author[0000-0003-3504-5316]{Benjamin J. Fulton} 
\affiliation{NASA Exoplanet Science Institute/Caltech-IPAC, MC 314-6, 1200 E. California Blvd., Pasadena, CA 91125, USA} 
\email{}

\author[0000-0003-2102-3159]{Rocio Kiman} 
\affiliation{Department of Physics, University of California, Santa Barbara, Santa Barbara, CA 93106, USA} 
\email{}

\author[0000-0003-4022-6234]{Marvin Morgan} 
\affiliation{Department of Physics, University of California, Santa Barbara, Santa Barbara, CA 93106, USA} 
\email{}

\author[0000-0002-4290-6826]{Judah Van Zandt} 
\affiliation{Department of Physics, University of California, Santa Barbara, Santa Barbara, CA 93106, USA} 
\email{}

\author[0000-0002-6618-1137]{Jerry W. Xuan} 
\altaffiliation{51 Pegasi b Fellow} 
\affiliation{Department of Physics, University of California, Santa Barbara, Santa Barbara, CA 93106, USA}
\email{}
\author[0000-0001-7961-3907]{Samuel W. Yee} 
\altaffiliation{51 Pegasi b Fellow} 
\affiliation{Department of Physics \& Astronomy, University of California, Los Angeles, CA 90095, USA} 
\email{}
\author[0000-0002-2696-2406]{Jingwen Zhang} 
\affiliation{Department of Physics, University of California, Santa Barbara, Santa Barbara, CA 93106, USA} 
\email{}

\author[0000-0002-2445-5275]{Ryan J. Foley} 
\affiliation{Department of Astronomy and Astrophysics, University of California, Santa Cruz, CA 95064, USA} 
\email{}

\author[0000-0002-9305-5101]{Luke B. Handley} 
\altaffiliation{NSF Graduate Research Fellow} 
\affiliation{Department of Astronomy, California Institute of Technology, Pasadena, CA 91125, USA} 
\email{} 

\author[0000-0002-6267-0849]{Jared R. Kolecki}
\affiliation{Department of Physics and Astronomy, University of Notre Dame, Notre Dame, IN 46556, USA}
\email{}

\author[0009-0006-4095-4097]{Emma McIntyre}
\affiliation{Institute for Astronomy, University of Hawaii at Manoa, 2680 Woodlawn Drive, Honolulu, HI 96822, USA}
\email{} 

\author[0000-0003-2657-3889]{Nicholas Saunders}
\affiliation{Department of Astronomy, Yale University, New Haven, CT 06511, USA}
\email{}

\begin{abstract} 
Gaia Data Release 4 (DR4) contains thousands of planet candidates, which promise to yield new insights into the properties and formation of planets, provided they can be confirmed or statistically validated. The dominant false positive is a binary of two nearly equal brightness stars that results in a small photocenter motion. DR4 includes an estimate of each candidate's false positive probability. We tested these predictions by obtaining Keck/HIRES spectra of \val{all}{n-meas-total} planet candidate hosts. We chose targets where the astrometric orbit predicts well-separated spectral lines for the twin binary scenario. Among \val{cool}{n-meas} cool stars (M1.5--M4), we found \val{cool}{n-sb2} double-lined binaries (SB2s), compared to \val{cool}{exp-lo-1sig}--\val{cool}{exp-hi-1sig} predicted by the Gaia team (1$\sigma$). Among \val{hot}{n-meas} hot stars below the Kraft break (F8--G9), we found none, compared to \val{hot}{exp-lo-1sig}--\val{hot}{exp-hi-1sig} predicted. Stars above the Kraft break, often rendering SB2 searches inconclusive. In this sample, the measured rates of SB2s are consistent with the Gaia team's predictions at the $\sim$2$\sigma$ level, although our measured SB2 rates are lower than expected for G stars and higher than expected for M stars. For F8--G9 hosts, candidates with a high published probability of having a dark companion ($\pdark > 0.85$) are at least as pure against near-twin binaries as the Gaia team predicts and demographic studies could proceed with these candidates alone, factoring in the published FP rates. Cool hosts suffer significant contamination ($\gtrsim$50\%), and demographic studies should remove these false positives first. 

\end{abstract} 

\section{Introduction}
\begin{figure*} 
\centering 
\includegraphics[width=\textwidth]{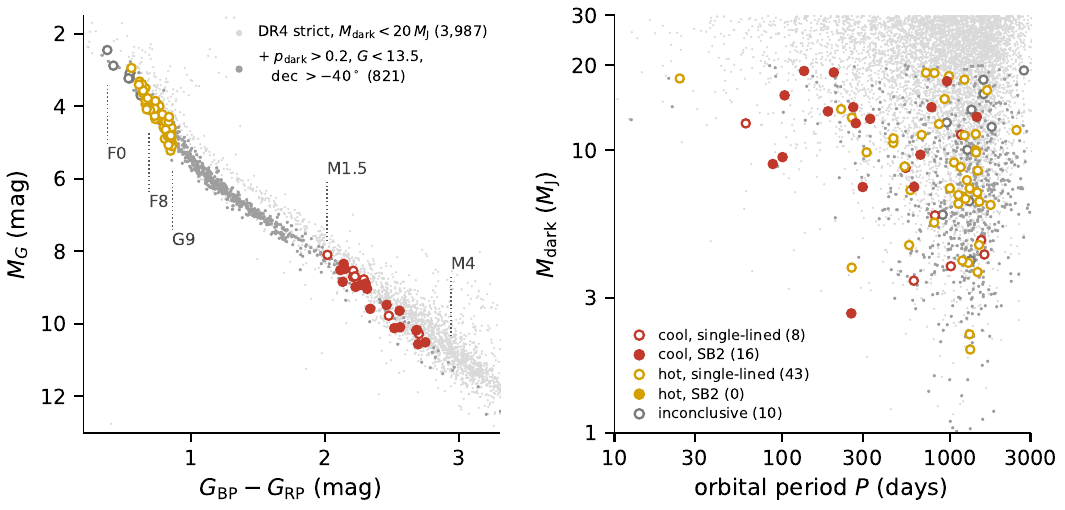} 
\caption{{\bf Selected targets.} Left: Gaia color--magnitude diagram. Light gray points show the DR4 strict sample with $M_\mathrm{dark} < 20\,M_\mathrm{J}$ and dark gray points show the subset that passes our cuts on \pdark, $G$, and declination. Gray open circles mark inconclusive targets: those not yet observed and those whose lines are too broad for an SB2 test. Right: Gaia's dark-companion mass $M_\mathrm{dark}$ against orbital period $P$. Dotted lines mark the spectral types that bound our samples: F0--G9 for the hot sample, of which we interpret F8 (the Kraft break) to G9, and M1.5--M4 for the cool sample.}
\label{fig:hr} 
\end{figure*} 

The study of extrasolar planets has revealed profound insights into the physics of planet formation. Many advances have been powered by systematic searches over large numbers of stars and demographic trends that have emerged from the discovered planets. For example, long-baseline RV surveys and direct imaging surveys of $\mathcal{O}(10^3)$ stars have shown that $\sim$20\% of stars host a Jovian-mass planet and that most of these planets orbit between 1 and 10~au \citep{winn2024,bowler2018}. This peak suggests an optimal orbital distance for forming giant planets, perhaps set by the onset of the iceline beyond ${\sim}1$\,au and the declining disk surface density and planet accretion rates beyond ${\sim}10$\,au. These Jovians also occur preferentially around metal-rich stars \citep{fischer2005}, supporting the theory of giant planet formation by core-accretion \citep{pollack94}. Within 1~au, Kepler revealed that close-in planets smaller than Neptune are ubiquitous, far outnumber the Jovians, and are bifurcated into super-Earths and sub-Neptunes (see, e.g., the review by \citealt{winn2024}).

Gaia's fourth data release (DR4, \citealt{gaiadr4}) includes epoch astrometry together with a systematic search for Keplerian orbits, providing a new window into the properties of Jovian-and-higher-mass planets between 1 and 5 au. DR4's {\tt OrbitalAlternative} table (a.k.a. the {\tt K1A0} table) lists \val{allsky}{n-orbits} sources within about 200 pc ($\varpi + \sigma_\varpi > 5$ mas) where the preferred astrometric model consists of the five standard parameters, a single Keplerian orbit, and no acceleration. Of these, \val{allsky}{n-lt20} imply dark-companion masses below 20~$M_\mathrm{J}$ \citep{sahlmann2026}. 

These planet candidates are published at several levels of confidence, with \val{allsky}{n-strict} in the `strict' sample and \val{allsky}{n-gold} in the `gold' sample (SpT = G9--M1.5 or \Mstar = \val{allsky}{m-gold-lo}--\val{allsky}{m-gold-hi}~\Msun, \citealt{gaiasegransan2026}). The suitability of these objects to immediate demographic work depends on the purity of this sample. Without additional follow-up, a large, uncorrected false-positive rate would bias Gaia's occurrence rates and wash out physically meaningful features in the planet population. 

DR3 offered a first look at Gaia's sample of sub-stellar objects. \citet{holl2023} fit Keplerian orbits to 34 months of epoch astrometry of stars identified from a blind search of $\sim$2$\times10^6$ stars and a targeted search of $\sim$2$\times10^4$ stars of interest (e.g., previously known planet hosts). They checked for twin binaries using the color–magnitude diagram and archival RVs, but did not include a target-by-target binary probability. In total, they reported 69 candidates with $M < 120~\Mjup$, assuming a solar mass host. 

\citet{stefansson2025} obtained spectra of 28 of these candidates (KM spectral type). They found 21 were twin binaries, found two were genuinely sub-stellar (confirmed by RVs), and could not classify the remainder. This implied a $\approx$75--90\% false positive rate among Gaia DR3 sub-stellar objects. Related studies by \cite{marcussen2023} and \cite{marcussen2026} also found similarly high rates. 

In DR4, the Gaia team provided a quantitative estimate of the probability a given astrometric orbit is due to a dark companion, \pdark. In brief, the Gaia team predicts a target's $M_G$ given its color and, where available, its GSP-Spec spectroscopic metallicity \citep{palicio2026}. It then compares this value to the observed $M_G$. Targets that are over-luminous relative to this prediction are likely binaries. Gaia converts this excess into \pdark by fitting the distribution of excesses with two components, one for stars with dark companions and one for stars with luminous companions, whose relative rate is measured from the data \citep{gaiasegransan2026}. Luminous companions are harder to exclude where the main sequence is broad, due to age and metallicity effects, and where they are intrinsically more prevalent. The \pdark is largest for G9--M1.5 hosts because the main sequence is narrow and excess flux is a strong indicator of a binary. Hotter and cooler stars exhibit a wider scatter, and thus excess flux is less conclusive, resulting in lower \pdark. 

In this paper, we present an early assessment of the accuracy of \pdark. This effort is part of the larger Gaia Exoplanet Orbits, Demographics, and Evolution Survey (GEODES), a broad follow-up effort anchored by spectroscopic and imaging facilities at Keck and Lick Observatories \citep[see also][]{vanzandt2026,bowler2026}. This study was inspired by key efforts to constrain the false positive rate of Kepler candidates early in the mission. For Kepler, the dominant false positive scenario was bound or background eclipsing binaries that mimicked the signal of transiting planets. Still, for most of Kepler's planet candidates, the false positive rate was shown to be $\lesssim 10\%$ \citep{morton2011,fressin2013}. For systems with multiple transiting planets, this rate was even lower, $\lesssim 1\%$ \citep{lissauer2012}. These studies established that the Kepler candidate sample was pure enough for demographic work to proceed without Doppler confirmation of each candidate.

We describe our experimental design in Section~\ref{sec:sample}, our observations in Section~\ref{sec:obs}, and our detection of double-lined binaries in Section~\ref{sec:sb2}.
We compare the number of detected binaries with the \pdark predictions in Section~\ref{sec:rates} and discuss the implications for Gaia exoplanet demographics in Section~\ref{sec:conclusion}.

\begin{figure*} 
\centering 
\includegraphics[width=\textwidth]{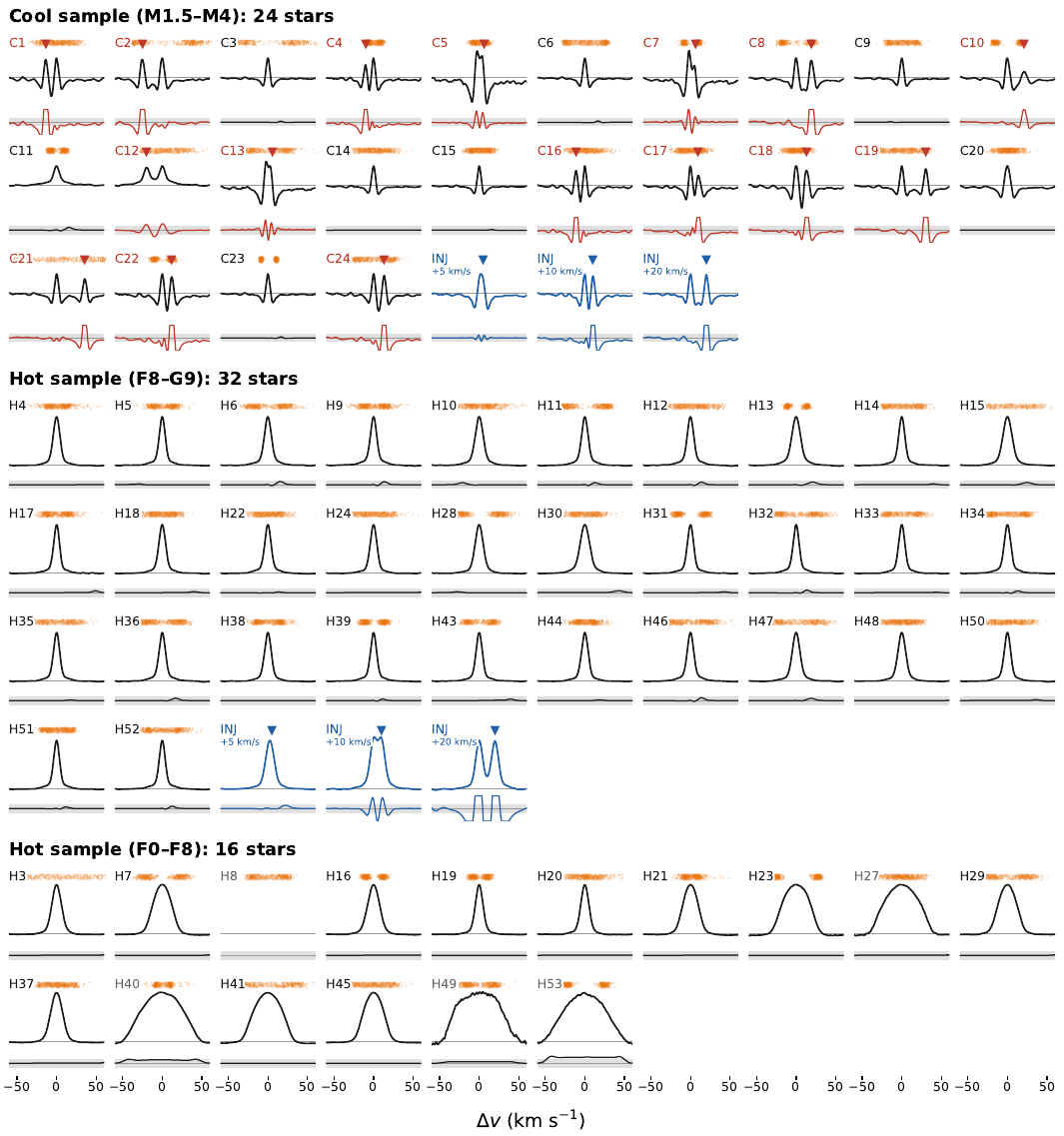} 
\caption{{\bf Gallery of CCFs showing detected SB2s and likely single stars.} Top: CCFs of the cool sample. Detected SB2s are labeled in red. Orange points show the $\Delta v$ predicted for a luminous twin at the time of the observation. The strip below each CCF shows the difference between the best-fit two-star and one-star models in units of the star's detection threshold $D_\mathrm{thr}$ (gray band, see Section~\ref{sec:sb2}). Blue CCFs (INJ) show equal-flux twins injected at $\Delta v = 5$, 10, and 20\,km\,s$^{-1}$ into a representative target. Middle: same for the F8--G9 sample. Bottom: same for the F0--F8, where there is a high prevalence of lines broader than \val{fast}{fwhm-cut}\,km\,s$^{-1}$ (FWHM), making our SB2 search inconclusive.}
\label{fig:gallery} 
\end{figure*} 

\section{Experimental Design} 
\label{sec:sample} 

Our goal was to efficiently assess the reliability of the tabulated \pdark values with Keck/HIRES immediately after the Gaia DR4 data release on December 2, 2026. Our starting point was the \val{allsky}{n-strict} candidates in the DR4 strict sample with $M_\mathrm{dark} < 20$\,$M_\mathrm{J}$.  We next selected stars where $\pdark > 0.2$, $G < 13.5$, and declination $> -40^\circ$, a total of \val{allsky}{n-cuts} targets. We opted against starting from the `official' DR4 exoplanet list \citep{sozzetti2026}, because it was selected on \pdark and several other related probabilities, which would complicate our tests of \pdark. Nonetheless, there is significant overlap between the two samples: \val{allsky}{n-cuts-on-list} of the \val{allsky}{n-cuts} are on the exoplanet list. 

Figure~\ref{fig:hr} shows where our selected hosts reside in the HR diagram. Because the photometric test behind \pdark is most decisive for G9--M1.5 hosts, we focused on hotter and cooler stars, where more twin binaries are expected: \val{hot}{n-pool} F0--G9 stars and \val{cool}{n-pool} M1.5--M4 dwarfs (as defined by Gaia's {\tt spectral\_type\_eem} column; \citealt{gaiasegransan2026}).  

We prioritized targets whose predicted $|\Delta v|$ during our observing campaign was large enough for us to detect a twin (typically $>$$ 5 $\,km\,s$^{-1}$; see Section~\ref{sec:sb2}). We drew 300 samples of the orbit from the Gaia DR4 solution and its covariance matrix and for each draw, computed the luminous companion whose mass and flux ratio reproduce the observed photocentric orbit given a main-sequence mass--luminosity relation \citep{pecaut2013}. This near-twin solution predicts the velocity separation $\Delta v$ and flux ratio $F_2/F_1$ of the two stars at any epoch. We then computed \Cref, the probability that a single spectrum at a reference S/N of 35 would reveal the twin on the star's best night between 2026 December 9 and 2027 January 31, by averaging our detection completeness (Section~\ref{sec:sb2}) over the draws. The reference S/N was chosen to be close to the minimum target S/N (see Section~\ref{sec:obs}). (After observing, we recomputed this probability at the as-observed S/N and date, \Cobs, see Section~\ref{sec:rates}). 

We selected targets that were both accessible from Maunakea and had informative spectra, $\Cref > 0.7$, which left \val{all}{n-sel-total} targets. The cut in \Cref favored orbital phases near the extremes of the velocity curve and, to a lesser extent, edge-on orbits. 

Because \Cref depends only on the astrometric orbit, a planet host and a twin binary with the same orbit have the same \Cref, so this requirement does not preferentially select binaries. It does favor shorter orbital periods. A single spectrum is highly informative when the predicted $|\Delta v| \gtrsim 10$\,km\,s$^{-1}$, and the maximum separation of a twin binary declines as $P^{-1/3}$, so long-period twins spend less of their orbits at detectable $|\Delta v|$. The effect is modest for the hot sample (the median $P$ is \val{hot}{p-med-sel} days, compared to \val{hot}{p-med-pool} days for all stars passing our other cuts) and larger for the cool sample (\val{cool}{p-med-sel} compared to \val{cool}{p-med-pool} days), whose lower-mass twins have smaller separations.

The hot sample comprises \val{hotall}{n-sel} F0--G9 stars with $G = \val{hotall}{g-min}$--$\val{hotall}{g-max}$. Gaia assigns nearly all of them high \pdark, with a median of \val{hotall}{pdark-med}. The cool sample comprises \val{cool}{n-sel} M1.5--M4 dwarfs with $G = \val{cool}{g-min}$--$\val{cool}{g-max}$. Gaia assigns stars later than M1.5 systematically lower \pdark, and the stars in our cool sample have $\pdark = \val{cool}{pdark-min}$--$\val{cool}{pdark-max}$. These two samples are shown in Figure~\ref{fig:hr}.

\section{Observations} 
\label{sec:obs} 

We observed our targets with the High Resolution Echelle Spectrometer \citep[HIRES;][]{vogt1994} on the Keck~I telescope between \val{obs}{date-first} and \val{obs}{date-last} (UT). Observations were executed as part of the California Planet Search queue \citep{howard2010cps} which is automatically scheduled using the AstroQ software package \citep{lubin2026}. We used the B5 and C2 deckers to achieve an effective resolution of $R \approx 60{,}000$ and used the exposure meter to achieve a minimum S/N of 30 per reduced pixel on blaze near 5500~\AA. Brighter targets, which would have been overhead-limited at this S/N, were observed to higher S/N.

\section{Search for Twin Binaries} 
\label{sec:sb2}

We searched each spectrum for a second set of lines by cross-correlation, following \citet{salazar2026} with minor modifications. We cross-correlated the spectrum with a line mask from the ESPRESSO pipeline \citep{pepe2021} matched to the star's effective temperature (F9, G8, or M2) and normalized the cross-correlation function (CCF) to the height of its primary peak. We then fit the CCF with both single- and double-star models. For the single star fit, we computed the CCFs of a bank of empirical single-star templates using the same mask as the target star. Each template may be adjusted by varying the following four free parameters: its height, its velocity offset, the width of a Gaussian broadening kernel, and the $v \sin i$ of a rotational broadening kernel \citep{gray2005}. (More accurate broadening prescriptions exist, but our intention is to produce a good match to the observed CCFs not accurately measure $v \sin i$, a more difficult task). The two-star model adds a second copy of the first CCF with two parameters: its height and its velocity separation $\Delta v$ from the first. We quote the ratio of the two CCF peak heights as an approximate flux ratio, $(F_2/F_1)_\mathrm{CCF}$. The two ratios are equal only if the stars have the same spectrum.

To search for SB2s systematically, we defined a detection statistic $D$, the largest difference between the best-fit one- and two-star model CCFs. We report an SB2 when $D$ exceeds a threshold $D_\mathrm{thr}$. Choosing $D_\mathrm{thr}$ selects an operating point on the detector's receiver operating characteristic (ROC) curve \citep{fawcett2006}; it trades sensitivity against false alarms: a lower threshold recovers fainter companions but misidentifies more single stars as binaries.
 
For any truly single target star, there will be differences between its CCF and the best-fitting single-star CCF due to (1) real differences between the two stars' spectra and (2) photon noise. We adopted the following threshold:
\begin{equation}
D_\mathrm{thr} = \max\left(D_{\mathrm{floor}},\; k\,\sigma\right).
\end{equation}
$D_{\mathrm{floor}}$ depends on the line mask used and ranges from $\val{sb2cal}{floor-g8}$ for the G8 mask to $\val{sb2cal}{floor-m2}$ for the M2 mask. $D_{\mathrm{floor}}$ is high for M dwarfs because they exhibit high variability in their CCFs due to a larger number of blended lines. $\sigma$ is the scatter of the CCF about the two-component fit, and $k= \val{sb2cal}{noise-factor}$. Both $D_{\mathrm{floor}}$ and $k$ were calibrated to achieve a false alarm rate of 1\%. We do not attempt a decision when the fitted \vsini exceeds 30\,\kms.

We measured our completeness by injecting synthetic companions into spectra of single stars. For each of the F9, G8, and M2 masks, we paired held-out single stars, added the second spectrum to the first at equal flux with a velocity offset of 5--60\,km\,s$^{-1}$, and degraded the sum to a benchmark S/N\,=\,\val{comp}{snr}, the minimum S/N in this study. We recovered 100\% of equal-flux binaries with $|\Delta v| > 10$\,km\,s$^{-1}$ and \val{comp}{close}\% with $|\Delta v| = 5$--10\,km\,s$^{-1}$, where the two peaks begin to blend. In Figure~\ref{fig:gallery}, we include injections at several $\Delta v$ into representative targets as points of reference. 

\begin{figure*} 
\centering 
\includegraphics[width=\textwidth]{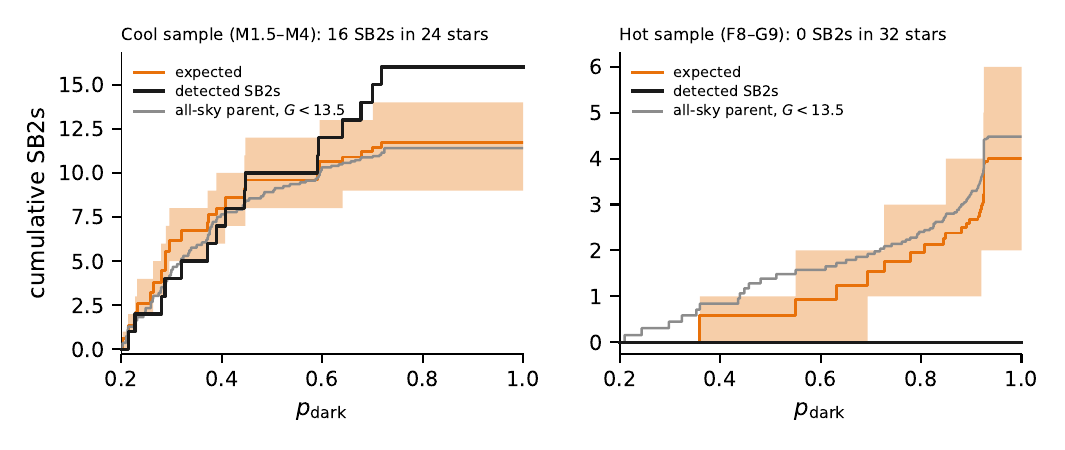} 
\caption{{\bf Comparison of observed and predicted SB2s.} Left: cumulative number of detected SB2s in the cool sample (black), with stars added in order of increasing \pdark, compared to Gaia's prediction for our targets (orange line) and its 68\% range (orange band). The gray line shows the prediction for a sample of the same size and detection probability drawn from all DR4 candidates in the same spectral range passing our cuts other than declination ($G < 13.5$). Right: same for the F8--G9 sample. The cool sample has more SB2s than predicted; the hot sample has fewer.} 
\label{fig:cumulative} 
\end{figure*} 

\section{Rates of twin binaries} 
\label{sec:rates} 

Figure~\ref{fig:gallery} shows the CCF of every star alongside the expected $\Delta v$ of twin binaries drawn from the astrometric fits. For each star we compute \Cobs, the fraction of twin draws our spectrum would reveal. \Cobs can differ from \Cref (Section~\ref{sec:sample}). We computed \Cref at a reference S/N on each star's best night, while \Cobs corresponds to the {\em as observed} S/N and date. The median \Cobs is \val{all}{excl-med}\% and we list each star's \Cobs in Table~\ref{tab:targets}.

In the cool sample, we detected \val{cool}{n-sb2} SB2s, with $|\Delta v| = \val{sb2}{dv-min}$--$\val{sb2}{dv-max}$\,km\,s$^{-1}$ and approximate flux ratios of $(F_2/F_1)_\mathrm{CCF} = \val{sb2}{q-min}$--$\val{sb2}{q-max}$. In each case the observed separation falls at the separation predicted by the Gaia orbit, confirming that these companions are the luminous twins responsible for the astrometric signal. If \pdark is accurate, the probability that we detect an SB2 for star $i$ is $(1 - p_{\mathrm{dark},i})\,C_{\mathrm{obs},i}$. Summing over the \val{cool}{n-meas} stars of the cool sample, Gaia predicts  \val{cool}{exp-lo-1sig}--\val{cool}{exp-hi-1sig} SB2s (68\% confidence) and \val{cool}{n-sb2} or more \val{cool}{p-ge-obs}\% of the time. Figure~\ref{fig:cumulative} (left panel) shows the cumulative number of detected and predicted SB2s, with stars added in order of increasing \pdark. The detected SB2s follow the prediction at low \pdark and exceed it among the stars with the highest \pdark. 

Among the hot star sample, the typical width of CCFs rises rapidly above the Kraft break (\val{fast}{kraft-teff}\,K, F8;  \citealt{kraft1967}). Hotter stars have thin convective envelopes and remain rapid rotators over their lifetimes. All but \val{fast}{n-narrow} of the \val{fast}{n-meas} stars we observed above the break have FWHM $>$ \val{fast}{fwhm-cut}\,\kms. These widths are beyond the tested limit of the SB2 code. For these stars, a single-peaked CCF cannot conclusively rule out twin binaries that are consistent with the astrometry. We therefore split the sample at F8, corresponding to $G_\mathrm{BP}-G_\mathrm{RP} = \val{fast}{kraft-bprp}$ \citep{pecaut2013}. 

Among the \val{hot}{n-meas} F8--G9 stars below the Kraft break, we detected no SB2s. Gaia predicts \val{hot}{n-exp} SB2s with a 1$\sigma$ range of \val{hot}{exp-lo-1sig}--\val{hot}{exp-hi-1sig} and zero \val{hot}{p-zero}\% of the time.

To test whether \pdark is biased, we rescaled it by a common factor $\mu$ for every star in a sample, $\pdark \rightarrow \min(\mu\,\pdark, 1)$. A $\mu < 1$ means luminous companions are more common than Gaia predicts. We computed the likelihood of the observed SB2s and single-lined stars as a function of $\mu$. For the cool sample, the maximum likelihood $\mu = \val{cool}{mu-best}$ but has a broad 95\% interval (\val{cool}{mu-lo}--\val{cool}{mu-hi}). The lower bound comes almost entirely from two single-lined stars, \val{cool}{mu-drivers}. For the hot sample, the lack of SB2s provides only a lower limit on $\mu$. If $\mu$ were below \val{hot}{mu-lo}, we would detect no SB2s less than 5\% of the time, so $\mu > \val{hot}{mu-lo}$ at 95\% confidence. Thus, luminous twins are somewhat more common than predicted among cool stars and less common among hot stars.

Our search does not recover every false positive. Summing $(1 - \pdark)(1 - \Cobs)$ over the observed stars, we expect to have missed \val{all}{n-missed} luminous twins because of unfavorable $\Delta v$ on the night observed. This incompleteness is already included in the predictions above. Our test is also insensitive to false positives that are not near twins, such as hierarchical triples or companions too faint to detect in the spectrum, and to spurious orbital solutions. Our comparison therefore applies only to the near-twin false positives that \pdark is designed to capture.

Our targets are representative of Gaia's candidates that pass our brightness and spectral type cuts. The subset we observed was determined based on their observability from Maunakea in December 2026 and the phases of the candidates' orbits. Figure~\ref{fig:cumulative} compares the distribution of \pdark from our observed targets to those of all DR4 candidates passing our cuts at any declination (\val{hot}{n-parent-sky} hot and \val{cool}{n-parent-sky} cool; Kolmogorov--Smirnov $p = \val{hot}{ks-parent}$ and \val{cool}{ks-parent}). There are no F8--G9 stars fainter than $G = \val{hot}{g-max-parent-sky}$. Extending the cool-star parent sample to $G < 16$ shows a similar distribution ($p = \val{cool}{ks-parent-g16}$), although the twin-binary rate among the faintest targets may be different from the $G < 13.5$ subsample.

\section{Conclusion} 
\label{sec:conclusion} 

Our results support the view that the dominant false positives among Gaia planet candidates are binaries of two nearly equal stars. The rates of luminous companions follow the trend in Gaia's published \pdark, high for M dwarfs and low for F8--G9 stars. The cool sample has more and the hot sample fewer SB2s than predicted, each at about the $2\sigma$ level. 

For F8--G9 stars, exoplanet demographic work may already be possible with Gaia's candidates alone. Candidates with high \pdark ($> 0.85$) are at least as pure as Gaia predicts (about 90\%), and our non-detections of SB2s suggest the true contamination may be lower. A demographic study would need to account for this contamination, but it could be modeled using \pdark rather than removed star by star.

Among stars earlier than $\sim$F8, the prevalence of rapid rotators is so high that the simple, single-epoch spectroscopic tests described here are rarely definitive. Twin binary searches will require more sophisticated, perhaps multi-epoch observations. For example, CCF profiles that vary in phase with the predicted astrometric orbit would suggest a twin binary. 

Later-type stars have a much higher false-positive rate. Gaia assigns every M1.5--M4 dwarf in the strict sample with $M_\mathrm{dark} < 20\,M_\mathrm{J}$ $\pdark \leq \val{cool}{pdark-max-strict}$, and \val{cool}{n-sb2} of the \val{cool}{n-meas} M1.5--M4 dwarfs we observed are SB2s. Gaia's exoplanet candidate list \citep{sozzetti2026} includes \val{cool}{n-on-list} of the M dwarfs we observed, \val{cool}{n-sb2-on-list} of which are SB2s.

Demographic work on M-dwarf hosts will likely need to wait until these binaries are identified. Fortunately, observations like ours are inexpensive on a high-resolution spectrometer: one or two well-timed spectra at modest S/N are sufficient.

\begin{acknowledgments} 
This work has made use of data from the European Space Agency (ESA) mission \textit{Gaia} (\url{https://www.cosmos.esa.int/gaia}), processed by the \textit{Gaia} Data Processing and Analysis Consortium (DPAC, \url{https://www.cosmos.esa.int/web/gaia/dpac/consortium}). Funding for the DPAC has been provided by national institutions, in particular the institutions participating in the \textit{Gaia} Multilateral Agreement. 

Some of the data presented herein were obtained at Keck Observatory, which is a private 501(c)3 non-profit organization operated as a scientific partnership among the California Institute of Technology, the University of California, and the National Aeronautics and Space Administration. The Observatory was made possible by the generous financial support of the W. M. Keck Foundation. The raw Keck Observatory data presented herein, once public, can be accessed from the Keck Observatory Archive (KOA), which is operated by the W. M. Keck Observatory and the NASA Exoplanet Science Institute (NExScI), under contract with the National Aeronautics and Space Administration.

We wish to recognize and acknowledge the very significant cultural role and reverence that the summit of Maunakea has long had within the Native Hawaiian community. We are most fortunate to have the opportunity to conduct observations from this mountain.

Part of this work was completed at the Kavli Institute for Theoretical Physics (KITP) in Santa Barbara, which is supported in part by grant NSF PHY-2309135. We thank the institute for its hospitality. E.A.P. acknowledges extraordinary childcare support during the month following DR4 release from Alana Ju and Deborah Ju. J.W.X. is grateful for support from the Heising-Simons Foundation 51 Pegasi b Fellowship (grant \#2025-5887).

\end{acknowledgments} 

\facilities{Keck:I (HIRES), Gaia}

\software{Astropy \citep{astropy2022}, Matplotlib \citep{hunter2007}, NumPy \citep{harris2020}, pandas \citep{mckinney2010}, SciPy \citep{virtanen2020}} 

\section*{Use of Large Language Models} 
We used Claude (Fable 5.2 and Opus 5.5; Anthropic), a large language model, to help write the analysis code, produce the figures and tables, and draft and edit portions of the text. We reviewed this material and take full responsibility for the content of this paper.

\appendix 
\section{Target list} 
\label{sec:targets} 
\startlongtable
\begin{deluxetable*}{llccccccclccc}
\tabletypesize{\footnotesize}
\tablewidth{0pt}
\tablecaption{Targets\label{tab:targets}}
\tablehead{\colhead{Label} & \colhead{DR4 ID} & \colhead{ASOI} & \colhead{$G$} & \colhead{$G_\mathrm{BP}-G_\mathrm{RP}$} & \colhead{\pdark} & \colhead{$M_\mathrm{dark}$} & \colhead{$t_\mathrm{obs}$} & \colhead{S/N} & \colhead{Result} & \colhead{$(F_2/F_1)_\mathrm{CCF}$} & \colhead{$\Delta v$} & \colhead{\Cobs} \\ & & & (mag) & (mag) & & ($M_\mathrm{J}$) & & & & & (km\,s$^{-1}$) & }
\startdata
C1 & 56858946024989952 & 06665 & 11.8 & 2.23 & 0.59 & 7.4 & 10.3 & 39 & SB2 & 0.93 & $-13$ & 0.77 \\
C2 & 169748446253435136 & 06734 & 11.9 & 2.30 & 0.28 & 14.2 & 10.4 & 40 & SB2 & 0.92 & $-25$ & 0.98 \\
C3 & 299467939039225728 & \nodata & 11.3 & 2.48 & 0.59 & 3.5 & 9.2 & 39 & Sing. & \nodata & \nodata & 0.99 \\
C4 & 397929033510116608 & \nodata & 13.1 & 2.68 & 0.29 & 14.2 & 9.3 & 32 & SB2 & 0.73 & $-10$ & 0.73 \\
C5 & 411391728761889152 & 01776 & 13.5 & 2.31 & 0.39 & 7.4 & 9.3 & 37 & SB2 & 0.95 & $+6$ & 0.61 \\
C6 & 451800567787263872 & \nodata & 13.3 & 2.69 & 0.26 & 11.4 & 9.4 & 31 & Sing. & \nodata & \nodata & 0.87 \\
C7 & 610387184306604160 & 01625 & 13.3 & 2.34 & 0.72 & 17.5 & 12.4 & 31 & SB2 & 0.75 & $+6$ & 0.87 \\
C8 & 704734009345370368 & 06614 & 12.7 & 2.27 & 0.45 & 13.1 & 9.5 & 39 & SB2 & 0.92 & $+19$ & 0.97 \\
C9 & 721158750262003072 & 01668 & 13.2 & 2.21 & 0.20 & 4.8 & 18.6 & 37 & Sing. & \nodata & \nodata & 0.78 \\
C10 & 799796341573294976 & \nodata & 13.1 & 2.75 & 0.41 & 18.8 & 9.5 & 29 & SB2 & 0.44 & $+21$ & 1.00 \\
C11 & 2175799066014902912 & \nodata & 11.7 & 2.29 & 0.26 & 8.7 & 9.2 & 37 & Sing. & \nodata & \nodata & 0.75 \\
C12 & 2797876597243020160 & \nodata & 13.3 & 2.15 & 0.32 & 12.9 & 19.3 & 36 & SB2 & 0.91 & $-20$ & 0.84 \\
C13 & 2981291320196245120 & \nodata & 12.7 & 2.14 & 0.23 & 13.7 & 18.4 & 41 & SB2 & 0.94 & $+6$ & 0.94 \\
C14 & 2998408203680613376 & \nodata & 12.9 & 2.02 & 0.29 & 5.9 & 18.4 & 37 & Sing. & \nodata & \nodata & 0.77 \\
C15 & 3066108540514144256 & 03864 & 12.8 & 2.21 & 0.37 & 4.3 & 18.5 & 39 & Sing. & \nodata & \nodata & 0.70 \\
C16 & 3157635633623642368 & 06602 & 13.3 & 2.69 & 0.64 & 8.9 & 18.5 & 32 & SB2 & 0.79 & $-11$ & 0.76 \\
C17 & 3235885299189856384 & 03926 & 11.7 & 2.56 & 0.59 & 9.5 & 10.3 & 38 & SB2 & 0.78 & $+10$ & 0.78 \\
C18 & 3301334793985419904 & 03868 & 12.8 & 2.46 & 0.37 & 19.1 & 10.3 & 31 & SB2 & 0.84 & $+13$ & 0.70 \\
C19 & 3690339838934960256 & 03607 & 11.9 & 2.12 & 0.45 & 12.5 & 20.6 & 39 & SB2 & 0.90 & $+30$ & 0.83 \\
C20 & 4856589593427491328 & 04125 & 11.3 & 2.22 & 0.23 & 12.4 & 9.4 & 37 & Sing. & \nodata & \nodata & 0.63 \\
C21 & 4888451584974465024 & \nodata & 13.3 & 2.56 & 0.21 & 15.6 & 9.4 & 30 & SB2 & 0.79 & $+35$ & 0.94 \\
C22 & 5134033962372483584 & 04331 & 12.6 & 2.13 & 0.68 & 9.6 & 9.2 & 39 & SB2 & 0.91 & $+12$ & 0.91 \\
C23 & 5159135847194297600 & 04350 & 12.1 & 2.70 & 0.30 & 3.9 & 9.5 & 37 & Sing. & \nodata & \nodata & 0.89 \\
C24 & 5645479806157346688 & 07016 & 10.8 & 2.52 & 0.70 & 2.6 & 18.5 & 37 & SB2 & 0.96 & $+13$ & 0.90 \\
H1$^a$ & 138456349621960064 & 02088 & 8.6 & 0.54 & 0.93 & 15.8 & \nodata & \nodata & \nodata & \nodata & \nodata & \nodata \\
H2 & 149005270337201792 & 02085 & 7.9 & 0.81 & 0.92 & 4.1 & \nodata & \nodata & \nodata & \nodata & \nodata & \nodata \\
H3$^a$ & 182461725546788480 & 06698 & 6.3 & 0.64 & 0.93 & 17.9 & 10.4 & 180 & Sing. & \nodata & \nodata & 0.93 \\
H4 & 183396757106112896 & 01406 & 9.0 & 0.77 & 0.55 & 16.3 & 18.6 & 179 & Sing. & \nodata & \nodata & 0.79 \\
H5 & 402190568780187648 & 06556 & 10.4 & 0.84 & 0.91 & 6.8 & 18.3 & 79 & Sing. & \nodata & \nodata & 0.84 \\
H6 & 412577277180678272 & 01415 & 8.6 & 0.75 & 0.93 & 9.8 & 9.2 & 80 & Sing. & \nodata & \nodata & 0.94 \\
H7$^a$ & 430690219417639680 & 01165 & 8.0 & 0.66 & 0.93 & 13.0 & 9.2 & 125 & Sing. & \nodata & \nodata & 0.99 \\
H8$^a$ & 469838502722232960 & 01644 & 7.7 & 0.38 & 0.77 & 17.8 & 18.5 & 122 & Broad. & \nodata & \nodata & \nodata \\
H9 & 478917994862546176 & 01419 & 10.8 & 0.86 & 0.93 & 7.3 & 9.3 & 79 & Sing. & \nodata & \nodata & 0.86 \\
H10 & 517399012048957312 & 01782 & 8.6 & 0.73 & 0.93 & 3.7 & 9.2 & 80 & Sing. & \nodata & \nodata & 0.82 \\
H11 & 637329067477530368 & 00071 & 7.6 & 0.81 & 0.93 & 7.3 & 9.5 & 128 & Sing. & \nodata & \nodata & 0.99 \\
H12 & 864325613854165760 & 01498 & 10.3 & 0.85 & 0.92 & 10.0 & 9.6 & 80 & Sing. & \nodata & \nodata & 0.85 \\
H13 & 874825056547179648 & 01403 & 8.4 & 0.83 & 0.92 & 6.6 & 9.4 & 84 & Sing. & \nodata & \nodata & 0.96 \\
H14 & 895533842659829504 & 02658 & 10.1 & 0.81 & 0.92 & 7.8 & 18.6 & 81 & Sing. & \nodata & \nodata & 0.84 \\
H15 & 961428192989499904 & 02667 & 6.6 & 0.70 & 0.93 & 3.8 & 18.6 & 179 & Sing. & \nodata & \nodata & 0.87 \\
H16$^a$ & 966886855903063808 & 01756 & 7.2 & 0.62 & 0.91 & 18.8 & 9.4 & 180 & Sing. & \nodata & \nodata & 0.90 \\
H17 & 1053892241800635776 & 02718 & 10.8 & 0.85 & 0.92 & 4.6 & 5.6 & 36 & Sing. & \nodata & \nodata & 0.85 \\
H18 & 1106947423055984896 & 02166 & 10.6 & 0.76 & 0.85 & 6.7 & 18.4 & 80 & Sing. & \nodata & \nodata & 0.78 \\
H19$^a$ & 1276118866220073472 & 01765 & 9.6 & 0.66 & 0.72 & 11.3 & 20.7 & 80 & Sing. & \nodata & \nodata & 0.76 \\
H20$^a$ & 1503662591427975680 & 06637 & 10.0 & 0.66 & 0.93 & 8.8 & 18.6 & 80 & Sing. & \nodata & \nodata & 0.73 \\
H21$^a$ & 1547160061698630144 & 02074 & 9.3 & 0.64 & 0.81 & 17.8 & 18.6 & 79 & Sing. & \nodata & \nodata & 0.71 \\
H22 & 1566469753622758016 & 02114 & 9.1 & 0.80 & 0.93 & 2.2 & 18.6 & 80 & Sing. & \nodata & \nodata & 0.76 \\
H23$^a$ & 1918687411545919232 & 02324 & 6.2 & 0.56 & 0.89 & 18.8 & 9.2 & 86 & Sing. & \nodata & \nodata & 1.00 \\
H24 & 1935843503792989696 & \nodata & 10.8 & 0.77 & 0.73 & 6.5 & 18.3 & 78 & Sing. & \nodata & \nodata & 0.81 \\
H25$^a$ & 1978424806011618816 & 02676 & 9.1 & 0.55 & 0.82 & 12.5 & \nodata & \nodata & \nodata & \nodata & \nodata & \nodata \\
H26 & 1980898535375160192 & 02532 & 11.0 & 0.85 & 0.92 & 10.0 & \nodata & \nodata & \nodata & \nodata & \nodata & \nodata \\
H27$^a$ & 2167290048613351168 & 02713 & 9.8 & 0.63 & 0.87 & 6.6 & 19.2 & 77 & Broad. & \nodata & \nodata & \nodata \\
H28 & 2168716591927342080 & 03075 & 9.6 & 0.69 & 0.88 & 15.2 & 9.2 & 80 & Sing. & \nodata & \nodata & 1.00 \\
H29$^a$ & 2198848918548722304 & 03085 & 8.4 & 0.68 & 0.86 & 14.0 & 9.2 & 80 & Sing. & \nodata & \nodata & 0.94 \\
H30 & 2219304267224644480 & 06652 & 10.4 & 0.86 & 0.93 & 4.6 & 19.2 & 81 & Sing. & \nodata & \nodata & 0.80 \\
H31 & 2440578577126302336 & 03110 & 7.5 & 0.81 & 0.69 & 7.2 & 18.3 & 130 & Sing. & \nodata & \nodata & 0.99 \\
H32 & 2495136928212024960 & \nodata & 10.3 & 0.83 & 0.93 & 18.3 & 9.3 & 81 & Sing. & \nodata & \nodata & 0.93 \\
H33 & 2510051837802709632 & 03194 & 10.2 & 0.79 & 0.81 & 12.4 & 19.3 & 80 & Sing. & \nodata & \nodata & 0.87 \\
H34 & 2559885724862728448 & 03139 & 9.2 & 0.83 & 0.93 & 6.9 & 9.4 & 81 & Sing. & \nodata & \nodata & 0.87 \\
H35 & 2664009647812107008 & 06623 & 11.1 & 0.85 & 0.84 & 11.3 & 18.3 & 78 & Sing. & \nodata & \nodata & 0.88 \\
H36 & 2950809937297858560 & 03523 & 9.8 & 0.85 & 0.92 & 9.0 & 9.4 & 80 & Sing. & \nodata & \nodata & 0.92 \\
H37$^a$ & 2978319752581308160 & 03884 & 9.3 & 0.64 & 0.92 & 11.4 & 18.4 & 78 & Sing. & \nodata & \nodata & 0.77 \\
H38 & 3380479015342121600 & 06751 & 6.7 & 0.73 & 0.90 & 4.0 & 18.4 & 182 & Sing. & \nodata & \nodata & 0.87 \\
H39 & 3471675632188916480 & 06627 & 9.4 & 0.81 & 0.93 & 8.7 & 18.7 & 83 & Sing. & \nodata & \nodata & 0.92 \\
H40$^a$ & 3610697371304770816 & 03879 & 7.0 & 0.54 & 0.87 & 19.2 & 18.6 & 175 & Broad. & \nodata & \nodata & \nodata \\
H41$^a$ & 3679242575447826432 & 04003 & 6.0 & 0.61 & 0.93 & 5.5 & 18.7 & 184 & Sing. & \nodata & \nodata & 0.94 \\
H42 & 3905603054348141440 & 03834 & 7.3 & 0.77 & 0.91 & 12.1 & \nodata & \nodata & \nodata & \nodata & \nodata & \nodata \\
H43 & 4809586295974087680 & 04456 & 10.1 & 0.83 & 0.36 & 7.1 & 9.4 & 79 & Sing. & \nodata & \nodata & 0.90 \\
H44 & 4895111807941472000 & 06823 & 10.4 & 0.73 & 0.89 & 11.8 & 18.4 & 78 & Sing. & \nodata & \nodata & 0.76 \\
H45$^a$ & 4967153630858709120 & 05376 & 7.5 & 0.67 & 0.93 & 2.0 & 19.3 & 126 & Sing. & \nodata & \nodata & 0.79 \\
H46 & 5054441763043570816 & \nodata & 10.4 & 0.86 & 0.93 & 4.1 & 9.4 & 79 & Sing. & \nodata & \nodata & 0.91 \\
H47 & 5103333467421759616 & 06853 & 9.7 & 0.74 & 0.78 & 10.6 & 9.3 & 81 & Sing. & \nodata & \nodata & 0.92 \\
H48 & 5113737527479548800 & 04782 & 9.1 & 0.70 & 0.93 & 9.8 & 9.3 & 78 & Sing. & \nodata & \nodata & 0.77 \\
H49$^a$ & 5170825137562024192 & 04401 & 9.0 & 0.42 & 0.87 & 13.9 & 9.3 & 77 & Broad. & \nodata & \nodata & \nodata \\
H50 & 5433606767339143552 & 06034 & 10.2 & 0.84 & 0.63 & 11.0 & 18.6 & 80 & Sing. & \nodata & \nodata & 0.80 \\
H51 & 5449704991954941824 & 04601 & 9.0 & 0.84 & 0.92 & 6.4 & 18.7 & 81 & Sing. & \nodata & \nodata & 0.81 \\
H52 & 5470311008089902080 & 04785 & 10.1 & 0.85 & 0.93 & 8.5 & 18.7 & 80 & Sing. & \nodata & \nodata & 0.86 \\
H53$^a$ & 5706189302022176128 & 05884 & 5.9 & 0.54 & 0.87 & 5.9 & 5.5 & 94 & Broad. & \nodata & \nodata & \nodata \\
\enddata
\tablecomments{Labels: C, cool sample (M1.5--M4); H, hot sample (F0--G9). Within each sample, labels follow Gaia source\_id. $^a$Hot star above the Kraft break ($G_\mathrm{BP}-G_\mathrm{RP} \leq$ 0.69); broad lines make our SB2 search inconclusive, and we do not interpret these stars. ASOI is the Gaia-ASOI number in the DR4 exoplanet candidate catalogue, where one exists. $(F_2/F_1)_\mathrm{CCF}$ (the CCF peak-height ratio, an approximate flux ratio) and $\Delta v$ (the velocity separation) are given for detected SB2s. $t_\mathrm{obs}$ is the time of our observation in days after the Gaia DR4 release (JD 2461376.5, 2026 December 2.0 UT). Result: SB2, double-lined; Sing., single-lined; Broad., lines too broad for an SB2 decision (H8 shows no CCF peak within $\pm60$\,km\,s$^{-1}$, likely because of extreme rotational broadening); \nodata, not observed. \Cobs is the probability that our spectrum would reveal a luminous twin, averaged over the Gaia orbit draws at the observed epoch and S/N (Section~\ref{sec:rates}); for single-lined stars it is the fraction of twin binaries excluded. Table~\ref{tab:targets} is also available in machine-readable format.}
\end{deluxetable*}

\bibliographystyle{aasjournalv7_lastnames} 
\bibliography{references} 

@article{morton2011,
  title={On the Low False Positive Probabilities of {Kepler} Planet Candidates},
  volume={738},
  ISSN={1538-4357},
  url={http://dx.doi.org/10.1088/0004-637X/738/2/170},
  DOI={10.1088/0004-637x/738/2/170},
  number={2},
  journal={The Astrophysical Journal},
  publisher={American Astronomical Society},
  author={Morton, Timothy D. and Johnson, John Asher},
  year={2011}, month=Aug,
  pages={170} }

@article{fressin2013,
  title={The False Positive Rate of {Kepler} and the Occurrence of Planets},
  volume={766},
  ISSN={1538-4357},
  url={http://dx.doi.org/10.1088/0004-637X/766/2/81},
  DOI={10.1088/0004-637x/766/2/81},
  number={2},
  journal={The Astrophysical Journal},
  publisher={American Astronomical Society},
  author={Fressin, Fran{\c{c}}ois and Torres, Guillermo and Charbonneau, David and Bryson, Stephen T. and Christiansen, Jessie and Dressing, Courtney D. and Jenkins, Jon M. and Walkowicz, Lucianne M. and Batalha, Natalie M.},
  year={2013}, month=Mar,
  pages={81} }

@article{lissauer2012,
  title={Almost All of {Kepler}'s Multiple-planet Candidates Are Planets},
  volume={750},
  ISSN={1538-4357},
  url={http://dx.doi.org/10.1088/0004-637X/750/2/112},
  DOI={10.1088/0004-637x/750/2/112},
  number={2},
  journal={The Astrophysical Journal},
  publisher={American Astronomical Society},
  author={Lissauer, Jack J. and Marcy, Geoffrey W. and Rowe, Jason F. and Bryson, Stephen T. and Adams, Elisabeth and Buchhave, Lars A. and Ciardi, David R. and Cochran, William D. and Fabrycky, Daniel C. and Ford, Eric B. and Fressin, Francois and Geary, John and Gilliland, Ronald L. and Holman, Matthew J. and Howell, Steve B. and Jenkins, Jon M. and Kinemuchi, Karen and Koch, David G. and Morehead, Robert C. and Ragozzine, Darin and Seader, Shawn E. and Tanenbaum, Peter G. and Torres, Guillermo and Twicken, Joseph D.},
  year={2012}, month=Apr,
  pages={112} }

@article{fischer2005,
  title={The Planet-Metallicity Correlation},
  volume={622},
  ISSN={1538-4357},
  url={http://dx.doi.org/10.1086/428383},
  DOI={10.1086/428383},
  number={2},
  journal={The Astrophysical Journal},
  publisher={American Astronomical Society},
  author={Fischer, Debra A. and Valenti, Jeff},
  year={2005}, month=Apr,
  pages={1102--1117} }

@inproceedings{vogt1994,
  title={{HIRES}: the high-resolution echelle spectrometer on the {Keck} 10-m Telescope},
  volume={2198},
  ISSN={0277-786X},
  url={http://dx.doi.org/10.1117/12.176725},
  DOI={10.1117/12.176725},
  booktitle={Instrumentation in Astronomy VIII},
  publisher={SPIE},
  author={Vogt, Steven S. and Allen, Steven L. and Bigelow, Bruce C. and Bresee, L. and Brown, William E. and Cantrall, T. and Conrad, Albert and Couture, M. and Delaney, C. and Epps, Harland W. and Hilyard, Darrie and Hilyard, David F. and Horn, E. and Jern, Neal and Kanto, D. and Keane, Michael J. and Kibrick, Robert I. and Lewis, James W. and Osborne, Jack and Pardeilhan, Gerard H. and Pfister, Terry and Ricketts, T. and Robinson, Lloyd B. and Stover, Richard J. and Tucker, Dean and Ward, Janice M. and Wei, Mingzhi},
  editor={Crawford, David L. and Craine, Eric R.},
  year={1994}, month=jun,
  pages={362--375} }

@article{howard2010cps,
  title={The {California} Planet Survey. {I}. Four New Giant Exoplanets},
  volume={721},
  ISSN={1538-4357},
  url={http://dx.doi.org/10.1088/0004-637X/721/2/1467},
  DOI={10.1088/0004-637x/721/2/1467},
  number={2},
  journal={The Astrophysical Journal},
  publisher={American Astronomical Society},
  author={Howard, Andrew W. and Johnson, John Asher and Marcy, Geoffrey W. and Fischer, Debra A. and Wright, Jason T. and Bernat, David and Henry, Gregory W. and Peek, Kathryn M. G. and Isaacson, Howard and Apps, Kevin and Endl, Michael and Cochran, William D. and Valenti, Jeff A. and Anderson, Jay and Piskunov, Nikolai E.},
  year={2010}, month=sep,
  pages={1467--1481} }

@article{lubin2026,
  title={{AstroQ}: Automated Scheduling of Cadenced Astronomical Observations},
  volume={171},
  ISSN={1538-3881},
  url={http://dx.doi.org/10.3847/1538-3881/ae2a2e},
  DOI={10.3847/1538-3881/ae2a2e},
  number={2},
  journal={The Astronomical Journal},
  publisher={American Astronomical Society},
  author={Lubin, Jack and Petigura, Erik A. and Mi{\v{s}}i{\'c}, Velibor V. and Van Zandt, Judah and Handley, Luke B.},
  year={2026}, month=Jan,
  pages={85} }

@article{marcussen2023,
  title={Spectroscopic Follow-up of Gaia Exoplanet Candidates: Impostor Binary Stars Invade the Gaia DR3 Astrometric Exoplanet Candidates},
  volume={165},
  ISSN={1538-3881},
  url={http://dx.doi.org/10.3847/1538-3881/acd53d},
  DOI={10.3847/1538-3881/acd53d},
  number={6},
  journal={The Astronomical Journal},
  publisher={American Astronomical Society},
  author={Marcussen, Marcus L. and Albrecht, Simon H.},
  year={2023}, month=jun,
  pages={266} }

@article{sahlmann2026,
  author={Sahlmann, J. and Delisle, J.-B. and Holl, B. and S{\'e}gransan, D. and Sozzetti, A. and Pinamonti, M. and Barbato, D. and Barbieri, A. and Cantero, C. and Chritin, M. and Giacobbe, P. and Lattanzi, M. G. and Licata, E. and Arenou, F. and Barbier, A. and Gavras, P. and Gracia-Abril, G. and Leclerc, N. and Mohamed, D. and Polidoro, A. and Portell, J. and Roux, W. and Sadowski, G. and Teyssier, D.},
  title={{Gaia} Data Release 4: Astrometric orbit determination for exoplanet discovery},
  journal={arXiv e-prints},
  year={2026},
  eprint={2612.02820},
  archivePrefix={arXiv}
}

@article{salazar2026,
  author={Salazar, William B. and Giacalone, Steven and Howard, Andrew W.},
  title={Automated Detection of Double-Lined Spectroscopic Binaries in High-Resolution Spectra and a Probabilistic Analysis of Stellar Multiplicity},
  journal={arXiv e-prints},
  year={2026},
  eprint={2609.09734},
  archivePrefix={arXiv}
}

@article{marcussen2026,
  author={Marcussen, Marcus L. and Albrecht, Simon H. and Kalinowski, Kamil K. and Winn, Joshua N. and Stef{\'a}nsson, Gu{\dh}mundur and Larsen, Jens Reersted and Gadeberg, Julie and Fitzmaurice, Evan and Schlaufman, Kevin and Mahadevan, Suvrath},
  title={Radial velocity follow-up of {Gaia} astrometric substellar companions: six confirmed brown dwarfs and 13 impostor binaries},
  journal={arXiv e-prints},
  year={2026},
  eprint={2609.08590},
  archivePrefix={arXiv}
}

@inbook{winn2024,
  title={Planet Occurrence: {Doppler} and Transit Surveys},
  ISBN={9783319306483},
  url={http://dx.doi.org/10.1007/978-3-319-30648-3_195-2},
  DOI={10.1007/978-3-319-30648-3_195-2},
  booktitle={Handbook of Exoplanets},
  publisher={Springer International Publishing},
  author={Winn, Joshua N. and Petigura, Erik},
  year={2024},
  pages={1--18} }

@inbook{bowler2018,
  title={Occurrence Rates from Direct Imaging Surveys},
  ISBN={9783319553337},
  url={http://dx.doi.org/10.1007/978-3-319-55333-7_155},
  DOI={10.1007/978-3-319-55333-7_155},
  booktitle={Handbook of Exoplanets},
  publisher={Springer International Publishing},
  author={Bowler, Brendan P. and Nielsen, Eric L.},
  year={2018},
  pages={1967--1983} }

@article{pollack94,
  title={Formation of the Giant Planets by Concurrent Accretion of Solids and Gas},
  volume={124},
  ISSN={0019-1035},
  url={http://dx.doi.org/10.1006/icar.1996.0190},
  DOI={10.1006/icar.1996.0190},
  number={1},
  journal={Icarus},
  publisher={Elsevier BV},
  author={Pollack, James B. and Hubickyj, Olenka and Bodenheimer, Peter and Lissauer, Jack J. and Podolak, Morris and Greenzweig, Yuval},
  year={1996}, month=Nov,
  pages={62--85} }

@article{holl2023,
  title={{Gaia} {Data Release 3}: Astrometric orbit determination with {Markov} chain {Monte Carlo} and genetic algorithms: Systems with stellar, sub-stellar, and planetary mass companions},
  volume={674},
  ISSN={1432-0746},
  url={http://dx.doi.org/10.1051/0004-6361/202244161},
  DOI={10.1051/0004-6361/202244161},
  journal={Astronomy \& Astrophysics},
  publisher={EDP Sciences},
  author={Holl, B. and Sozzetti, A. and Sahlmann, J. and Giacobbe, P. and S{\'e}gransan, D. and Unger, N. and Delisle, J.-B. and Barbato, D. and Lattanzi, M. G. and Morbidelli, R. and Sosnowska, D.},
  year={2023}, month=jun,
  pages={A10} }

@article{gaiasegransan2026,
  author={{Gaia Collaboration} and S{\'e}gransan, D. and Delisle, J. -B. and Sahlmann, J. and Mazeh, T. and Holl, B. and Cantero Mitjans, C. and Arenou, F. and Babusiaux, C. and Barbieri, A. and Pinamonti, M. and Sozzetti, A. and others},
  title={{Gaia} Data Release 4: Exploring the brown-dwarf desert and the architectures of multiple systems from stellar companions down to giant planets},
  journal={arXiv e-prints},
  year={2026},
  eprint={2612.06171},
  archivePrefix={arXiv}
}

@article{stefansson2025,
  title={{Gaia}-4b and 5b: Radial Velocity Confirmation of {Gaia} Astrometric Orbital Solutions Reveal a Massive Planet and a Brown Dwarf Orbiting Low-mass Stars},
  volume={169},
  ISSN={1538-3881},
  url={http://dx.doi.org/10.3847/1538-3881/ada9e1},
  DOI={10.3847/1538-3881/ada9e1},
  number={2},
  journal={The Astronomical Journal},
  publisher={American Astronomical Society},
  author={Stef{\'a}nsson, Gudmundur and Mahadevan, Suvrath and Winn, Joshua N. and Marcussen, Marcus L. and Kanodia, Shubham and Albrecht, Simon and Fitzmaurice, Evan and Mikulskyt{\.e}, On{\.e} and Ca{\~n}as, Caleb I. and Espinoza-Retamal, Juan I. and Zwart, Yiri and Krolikowski, Daniel M. and Hotnisky, Andrew and Robertson, Paul and Alvarado-Montes, Jaime A. and Bender, Chad F. and Blake, Cullen H. and Callingham, J. R. and Cochran, William D. and Delamer, Megan and Diddams, Scott A. and Dong, Jiayin and Fernandes, Rachel B. and Giovinazzi, Mark R. and Halverson, Samuel and Libby-Roberts, Jessica and Logsdon, Sarah E. and McElwain, Michael W. and Ninan, Joe P. and Rajagopal, Jayadev and Reji, Varghese and Roy, Arpita and Schwab, Christian and Wright, Jason T.},
  year={2025}, month=Feb,
  pages={107} }

@article{pecaut2013,
  title={Intrinsic Colors, Temperatures, and Bolometric Corrections of Pre-main-sequence Stars},
  volume={208},
  ISSN={1538-4365},
  url={http://dx.doi.org/10.1088/0067-0049/208/1/9},
  DOI={10.1088/0067-0049/208/1/9},
  number={1},
  journal={The Astrophysical Journal Supplement Series},
  publisher={American Astronomical Society},
  author={Pecaut, Mark J. and Mamajek, Eric E.},
  year={2013}, month=sep,
  pages={9} }

@article{fawcett2006,
  title={An introduction to {ROC} analysis},
  author={Fawcett, Tom},
  journal={Pattern Recognition Letters},
  volume={27},
  number={8},
  pages={861--874},
  year={2006},
  doi={10.1016/j.patrec.2005.10.010}
}

@article{pepe2021,
  title={{ESPRESSO} at {VLT}: On-sky performance and first results},
  author={Pepe, F. and Cristiani, S. and Rebolo, R. and Santos, N. C. and Dekker, H. and Cabral, A. and others},
  journal={Astronomy \& Astrophysics},
  volume={645},
  pages={A96},
  year={2021},
  doi={10.1051/0004-6361/202038306}
}

@article{palicio2026,
  title={{Gaia} Data Release 4: The General Stellar Parametriser from Spectroscopy ({GSP-Spec})},
  DOI={10.1051/0004-6361/202663310},
  journal={Astronomy \& Astrophysics},
  author={Palicio, P.A. and Recio-Blanco, A. and de Laverny, P. and Navarrete, C. and Ordenovic, C. and Nardetto, N. and Cristi-Cambiaso, N. and Stello, D. and Hon, M. and Bland-Hawthorn, J. and M{\'e}sz{\'a}ros, Sz. and {\'A}lvarez, M.A. and Tepper-Garc{\'i}a, T. and Manteiga, M. and Dafonte, C. and Fremat, Y. and Seabroke, G. and Smith, M. and Katz, D. and Pailler, F. and Creevey, O. and Spitoni, E. and Soubiran, C. and Abreu Aramburu, A. and Andrae, R. and Baig, S. and Bailer-Jones, C.A.L. and Bakker, J. and Barbier, A. and Baudeau, N. and Bellas-Velidis, I. and Brouillet, N. and Carballo, R. and Casamiquela, L. and Chiavassa, A. and Cooper, W.J. and Delchambre, L. and Dharmawardena, T.E. and Di Giacomo, F. and Dirk, M. and Drimmel, R. and Fouesneau, M. and Garabato, D. and Garc{\'i}a-Lario, P. and Gomez, A. and Grieger, B. and Hatzidimitriou, D. and Heiter, U. and Jamal, S. and Kordopatis, G. and Korn, A.J. and Lanzafame, A.C. and Lebreton, Y. and Lobel, A. and Lorca, A. and Marcellino, C.P. and Marshall, D.J. and Oreshina-Slezak, I. and Pallas-Quintela, L. and P{\'e}rez-Couto, X. and Poggio, E. and Robin, C. and Santove{\~n}a, R. and Sarro, L.M. and Schultheis, M. and Silvelo, A. and Smart, R.L. and Sordo, R. and Th{\'e}venin, F. and Torralba Elipe, G. and Trentin, E. and Ulla, A. and Utrilla, E. and Vallenari, A. and Zhao, H. and Zorec, J.},
  year={2026} }

@article{gaiadr4,
  author={{Gaia Collaboration} and Brown, A. G. A. and Vallenari, A. and Sahlmann, J. and de Bruijne, J. H. J. and Prusti, T. and Arenou, F. and Babusiaux, C. and Bakker, J. and Barbier, A. and Biermann, M. and Creevey, O. L. and Ducourant, C. and others},
  title={{Gaia} Data Release 4: Content and properties},
  journal={arXiv e-prints},
  year={2026},
  eprint={2612.06191},
  archivePrefix={arXiv}
}

@BOOK{gray2005,
       author = {{Gray}, David F.},
        title = "{The Observation and Analysis of Stellar Photospheres}",
         year = 2005,
    publisher = {Cambridge University Press},
          doi = {10.1017/CBO9781316036570},
       adsurl = {https://scixplorer.org/abs/2005oasp.book.....G}
}

@article{kraft1967,
  title={Studies of Stellar Rotation. V. The Dependence of Rotation on Age among Solar-Type Stars},
  volume={150},
  DOI={10.1086/149359},
  journal={The Astrophysical Journal},
  author={Kraft, Robert P.},
  year={1967},
  pages={551} }

@article{vanzandt2026,
  author={Van Zandt, Judah and others},
  title={{Gaia} Exoplanet Orbits, Demographics, and Evolution Survey ({GEODES}). {I}. Characteristics of Three Long-period Companions Accelerating their Host Stars},
  journal={ApJ},
  volume={1006},
  pages={222},
  year={2026},
  doi={10.3847/1538-4357/ae74cd},
  eprint={2605.23018},
  archivePrefix={arXiv}
}

@article{bowler2026,
  author={Bowler, Brendan P. and others},
  title={{Gaia} Exoplanet Orbits, Demographics, and Evolution Survey ({GEODES}). {II}. Nature, Nurture, and the Orbital Eccentricities of Super-Jupiters from {DR4} Epoch Astrometry},
  journal={arXiv e-prints},
  year={2026},
  eprint={2612.20585},
  archivePrefix={arXiv}
}

@article{sozzetti2026,
  author={{Gaia Collaboration} and Sozzetti, A. and Pinamonti, M. and Abbas, U. and Babusiaux, C. and Binnenfeld, A. and Damerdji, Y. and Gosset, E. and others},
  title={{Gaia} Data Release 4: The Exoplanet Candidate Catalogue},
  journal={arXiv e-prints},
  year={2026},
  eprint={2612.15775},
  archivePrefix={arXiv}
}

@ARTICLE{astropy2022,
       author = {{Astropy Collaboration} and Price-Whelan, Adrian M. and Lim, Pey Lian and Earl, Nicholas and Starkman, Nathaniel and Bradley, Larry and Shupe, David L. and Patil, Aarya A. and Corrales, Lia and Brasseur, C.~E. and others},
        title = "{The Astropy Project: Sustaining and Growing a Community-oriented Open-source Project and the Latest Major Release (v5.0) of the Core Package}",
      journal = {\apj},
         year = 2022,
        month = aug,
       volume = {935},
       number = {2},
          eid = {167},
        pages = {167},
          doi = {10.3847/1538-4357/ac7c74}
}

@ARTICLE{hunter2007,
       author = {{Hunter}, J.~D.},
        title = "{Matplotlib: A 2D Graphics Environment}",
      journal = {Computing in Science and Engineering},
         year = 2007,
       volume = {9},
       number = {3},
        pages = {90-95},
          doi = {10.1109/MCSE.2007.55}
}

@ARTICLE{harris2020,
       author = {{Harris}, Charles R. and {Millman}, K. Jarrod and {van der Walt}, St{\'e}fan J. and {Gommers}, Ralf and {Virtanen}, Pauli and {Cournapeau}, David and {Wieser}, Eric and {Taylor}, Julian and {Berg}, Sebastian and {Smith}, Nathaniel J. and others},
        title = "{Array programming with NumPy}",
      journal = {\nat},
         year = 2020,
        month = sep,
       volume = {585},
       number = {7825},
        pages = {357-362},
          doi = {10.1038/s41586-020-2649-2}
}

@INPROCEEDINGS{mckinney2010,
       author = {{McKinney}, Wes},
        title = "{Data Structures for Statistical Computing in Python}",
    booktitle = {Proceedings of the 9th Python in Science Conference},
       editor = {{van der Walt}, St{\'e}fan and {Millman}, Jarrod},
         year = 2010,
        pages = {56-61},
          doi = {10.25080/Majora-92bf1922-00a}
}

@ARTICLE{virtanen2020,
       author = {{Virtanen}, Pauli and {Gommers}, Ralf and {Oliphant}, Travis E. and {Haberland}, Matt and {Reddy}, Tyler and {Cournapeau}, David and {Burovski}, Evgeni and {Peterson}, Pearu and {Weckesser}, Warren and {Bright}, Jonathan and others},
        title = "{SciPy 1.0: Fundamental Algorithms for Scientific Computing in Python}",
      journal = {Nature Methods},
         year = 2020,
        month = feb,
       volume = {17},
        pages = {261-272},
          doi = {10.1038/s41592-019-0686-2}
}

\end{document}